\documentclass[11pt,a4paper]{article}

\usepackage[margin=2.6cm]{geometry}
\usepackage[T1]{fontenc}
\usepackage[utf8]{inputenc}
\usepackage{lmodern}
\usepackage{microtype}

\usepackage{amsmath,amssymb,amsfonts}

\usepackage{graphicx}
\usepackage{booktabs}

\graphicspath{{figures/}{./}}

\usepackage{xcolor}
\usepackage{url}

\usepackage[
    colorlinks=true,
    linkcolor=blue,
    citecolor=blue,
    urlcolor=blue
]{hyperref}

\newcommand{\Mcal}{\mathcal{M}}
\newcommand{\Ocal}{\mathcal{O}}

\newcommand{\RR}{\mathbb{R}}

\newcommand{\randround}{\operatorname{randround}}

\newcommand{\habcd}{\texorpdfstring{h\mbox{-}ABCD}{h-ABCD}}
\newcommand{\abcdoo}{\texorpdfstring{ABCD+$o^2$}{ABCD+o2}}
\newcommand{\habcdoo}{\texorpdfstring{h\mbox{-}ABCD+$o^2$}{h-ABCD+o2}}

\newcommand{\keywords}[1]{%
    \par\smallskip
    \noindent\textbf{Keywords: }#1
}

\title{
\textbf{
\habcdoo: A Hypergraph Artificial Benchmark
with Overlapping Communities and Outliers
}
}

\author{
Martin Waffo Kemgne$^{1,*}$ \quad
Jean-Loup Guillaume$^{1}$ \quad
Etienne Gael Tajeuna$^{2}$\\[0.25em]
Christophe Demko$^{1}$ \quad
Rokia Missaoui$^{2}$ \quad
Karell Bertet$^{1}$\\[0.9em]
\small $^{1}$L3i, La Rochelle Universit\'e, La Rochelle, France\\
\small $^{2}$Department of Computer Science and Engineering,\\
\small Universit\'e du Qu\'ebec en Outaouais (UQO), Gatineau, Quebec, Canada\\[0.4em]
\small $^{*}$Corresponding author:
\texttt{martin.waffo\_kemgne@univ-lr.fr}
}

\date{}

\begin{document}

\maketitle

\begin{abstract}
Synthetic benchmarks make it possible to evaluate community structure against a planted reference. The \habcd{} model extends the ABCD family to hypergraphs, but its communities form a partition. \abcdoo{}, in contrast, generates overlapping communities and outliers through a latent geometric construction, but only for graphs. We combine these two models in \habcdoo{}. The overlap and outlier layer follows \abcdoo{}, while hyperedge generation follows the incidence-based construction of \habcd{}. The main difficulty is that, once communities overlap, vertex memberships alone no longer necessarily identify a unique dominant community for a community-generated hyperedge. To resolve this ambiguity, we introduce a labeled incidence mechanism. The community incidence budget of a node is divided among its memberships, and each resulting incidence keeps the label of the membership that owns it. This preserves the target degree and gives every community-generated hyperedge a unique generative owner, even when its observed vertices have a strict majority in several overlapping communities. Experiments confirm the requested overlap and degree–membership correlation control, the expected behavior of outliers and background noise, and the validity of the simple hypergraph construction.
\keywords{Hypergraphs, Synthetic benchmark, Overlapping communities, Outliers, ABCD}
\end{abstract}

\section{Introduction}

Synthetic benchmarks play an important role in the evaluation of community detection algorithms. In empirical networks, the underlying community structure is generally unknown, making it difficult to assess whether an algorithm recovers the organization of the network. Synthetic benchmarks address this limitation by generating networks with a known planted community structure, against which inferred communities can be compared. They also provide a controlled setting in which network properties can be varied systematically, allowing algorithms to be evaluated across different regimes and at scales that may be difficult to obtain from empirical data.
LFR introduced a standard framework with heterogeneous degree and community size distributions \cite{lfr2009,lfr2008}. ABCD later provided a scalable alternative in which the degree of each node is divided between a community component and a background component \cite{abcd2021}. The same family has been extended to faster generation and to explicit outliers \cite{abcde2022,abcdoutlier2023}.

Many data sets contain interactions among more than two entities. Hypergraphs represent these interactions directly instead of replacing each group by pairwise links \cite{battiston2020,benson2016}. The \habcd{} benchmark adapts ABCD to this setting \cite{habcd2023}. It preserves power-law node degree and community size distributions, adds a distribution over hyperedge sizes, and controls the composition of community hyperedges. Its planted communities, however, still form a partition.

This assumption is restrictive because overlapping community structure is also common in empirical networks. A researcher can belong to several teams and a protein can participate in several functional groups \cite{palla2005,yang2014}. \abcdoo{} introduces overlapping communities and outliers through a hidden geometric space \cite{abcdoo2025}. Non-outliers first receive one primary membership, then primary communities grow around their latent centers and collect secondary members. The model also controls the mean number of memberships and the correlation between degree and membership multiplicity.

The two models therefore address complementary limitations. A direct combination of \habcd{} and \abcdoo{} is not well defined. In \habcd{}, planted communities form a partition, so a strict majority of vertices can identify at most one dominant community for a community-generated hyperedge. Once communities overlap, the same observed hyperedge may have a strict majority of vertices in several planted communities simultaneously. Consequently, the dominant community can no longer be inferred unambiguously from vertex memberships alone.  To resolve this ambiguity, we introduce labeled incidences. Each community incidence used during generation carries the label of the membership to which it has been allocated. Hyperedge ownership is then defined from these incidence labels rather than directly from the observed memberships of its vertices. Ownership is therefore a generative notion. It is used internally to preserve the community-hyperedge mechanism of \habcd{} in the presence of overlapping communities. The incidence labels determine which planted community owns a community-generated hyperedge during construction. Once the hypergraph has been generated, both the incidence labels and the generative owner are hidden and are not provided to community detection algorithms. The observed hypergraph contains only the vertices and hyperedges, while the planted overlapping cover is retained separately as benchmark ground truth.

Our model combines the geometric cover, outlier mechanism, and correlation control of \abcdoo{}, together with the hyperedge size and composition mechanisms of \habcd{}. Its main new component is the interface between these two constructions: each vertex's community incidence budget is distributed among its multiple memberships, the resulting incidences retain their community labels during hyperedge generation, and these labels determine hyperedge ownership. 
This is not equivalent to applying an a posteriori tie-breaking rule to overlapping vertex memberships that could assign an owner after generation. This would not preserve the provenance of community incidences and therefore would not retain the semantics of the \(w_{c,d}\) composition mechanism inherited from h-ABCD.
The resulting benchmark provides a controlled and scalable setting for evaluating community detection methods on hypergraphs with overlapping planted communities. A Python implementation and the experiments used in this paper are publicly available.

\section{Parent Models and Positioning}

ABCD decomposes the target degree of each node into community and background contributions \cite{abcd2021}. \habcd{} keeps this principle in a hypergraph configuration model \cite{habcd2023}. Its additional parameters are the maximum hyperedge size $L$, incidence volume shares $q_d$, and composition weights $w_{c,d}$. For a community hyperedge of size $d$, the value $w_{c,d}$ controls the proportion of skeletons with $c>d/2$ incidences from the dominant community. The majority, linear, and strict regimes of \habcd{} are reused without modification.

\abcdoo{} supplies the part that \habcd{} does not have \cite{abcdoo2025}. It chooses explicit outliers, embeds the remaining nodes in a latent unit ball, builds a primary partition, and grows each primary community around its barycenter. The growth parameter $\eta$ controls the average membership volume, while $\rho$ controls the correlation between node degree and membership multiplicity.

Table~\ref{tab:positioning} summarizes the division of roles. The proposed model is not a graph generator followed by a hypergraph transformation. Its cover comes from \abcdoo{}, while its interaction mechanism remains a native hypergraph configuration construction.

\begin{table}[t]
\centering
\caption{Positioning relative to the two parent models.}
\label{tab:positioning}
\small
\begin{tabular}{lccc}
\toprule
Property & \habcd{} & \abcdoo{} & \habcdoo{} \\
\midrule
Hypergraph interactions & yes & no & yes \\
Power-law degrees and sizes & yes & yes & yes \\
Background parameter $\xi$ & yes & yes & yes \\
Hyperedge size control $q_d$ & yes & no & yes \\
Composition control $w_{c,d}$ & yes & no & yes \\
Overlapping cover & no & yes & yes \\
Explicit outliers & no & yes & yes \\
Latent geometric cover & no & yes & yes \\
Degree and membership correlation $\rho$ & no & yes & yes \\
Owner under overlap & not needed & not applicable & labeled incidences \\
\bottomrule
\end{tabular}
\end{table}

\section{The \habcdoo{} Construction}

We only detail the steps that are changed by the combination of the two parent models. Degree and primary community size sampling, random rounding, the latent geometric construction, the $q_d$ scheduler, the $w_{c,d}$ regimes, and the basic configuration mechanisms follow the corresponding parent model unless stated otherwise.

Let $V=\{1,\ldots,n\}$ and let $\Ocal\subseteq V$ be the outlier set, with $|\Ocal|=s_0$. The target degree of node $i$ is denoted by $X_i$, following the notation of ABCD. For a non-outlier $i$, let
$
\Mcal_i=\{j:i\in C_j\},
r_i=|\Mcal_i|
$
be its planted memberships and membership multiplicity.

\subsection{Overlapping cover and assignment of degrees}

The primary partition and the overlapping cover are generated as in \abcdoo{} \cite{abcdoo2025}. Non-outliers are placed in a latent ball of dimension $d_{\rm ref}$. Primary communities have sizes $\hat s_1,\ldots,\hat s_\ell$ with
$
\sum_{j=1}^{\ell}\hat s_j=n-s_0.
$
Each primary community is then grown around its barycenter to the target size
$
s_j=\randround(\eta\hat s_j),
$
where $\randround(x)$ denotes randomized rounding: if $x=\lfloor x\rfloor+\theta$, with $\theta\in[0,1)$, then $\randround(x)=\lfloor x\rfloor+1$ with probability $\theta$ and $\randround(x)=\lfloor x\rfloor$ otherwise. Hence,
$
\mathbb E[\randround(x)]=x.
$
The achieved mean membership is therefore
\begin{equation}
\widehat{\eta}
=
\frac{1}{n-s_0}
\sum_{i\notin\Ocal}r_i
=
\frac{1}{n-s_0}
\sum_{j=1}^{\ell}|C_j|.
\label{eq:eta}
\end{equation}

The degree multiset is sampled before the cover is built, but its assignment to non-outlier vertices is delayed until the multiplicities $r_i$ are known. This order is necessary because $\rho$ concerns the association between degree and membership multiplicity. For a trial parameter $\alpha\in\RR$, an eligible latent element $v$ is selected with weight proportional to
\begin{equation}
r_v^\alpha.
\label{eq:alpha}
\end{equation}
Positive $\alpha$ favors the assignment of large degrees to vertices with many memberships. Negative $\alpha$ favors the opposite. A binary search over $\alpha$ is used to approach the requested Pearson correlation $\rho$. The implementation reports the achieved correlation because a finite multiplicity distribution can restrict the values that are attainable.

\subsection{Incidence budgets and labeled tickets}

For a non-outlier $i$, given a noise parameter $\xi\in[0,1]$, its target degree $X_i$ is split into a community incidence budget $Y_i$ and a background incidence budget $Z_i$:
\begin{equation}
X_i=Y_i+Z_i,
\qquad
Z_i=\randround(\xi X_i).
\label{eq:degree_split}
\end{equation}

For an outlier,
\begin{equation}
Y_i=0,
\qquad
Z_i=X_i.
\label{eq:outlier_split}
\end{equation}
Thus an outlier can occur in background hyperedges but receives no planted community incidence.

The main change required by overlap occurs when $r_i>1$. Copying all $Y_i$ incidences into every membership would multiply the degree. Instead, the community budget is divided as uniformly as possible among the memberships. For $j\in\Mcal_i$, let $a_{ij}\geq 0$ be an integer satisfying
\begin{equation}
\sum_{j\in\Mcal_i} a_{ij}=Y_i,
\qquad
|a_{ij}-a_{ik}|\leq 1
\quad
(j,k\in\Mcal_i).
\label{eq:ticket_allocation}
\end{equation}

The balanced allocation avoids privileging one membership of an overlapping node while preserving its total community incidence budget. When $Y_i<r_i$, some memberships necessarily receive zero community incidences for that vertex. This does not alter the planted cover: membership and incidence allocation play distinct roles, and the balanced rule simply distributes the available community incidence budget as uniformly as possible among the memberships. Write
\begin{equation}
Y_i=q_i r_i+b_i,
\qquad
q_i=\left\lfloor\frac{Y_i}{r_i}\right\rfloor,
\qquad
0\leq b_i<r_i.
\label{eq:euclidean_ticket_split}
\end{equation}
Then $b_i$ memberships receive $q_i+1=\lceil Y_i/r_i\rceil$ incidences, while the remaining $r_i-b_i$ memberships receive $q_i=\lfloor Y_i/r_i\rfloor$ incidences. The $b_i$ memberships receiving the extra incidence are selected uniformly among the memberships of $i$. This construction gives both exact conservation and the balance condition in Eq.~\eqref{eq:ticket_allocation}.

For example, if $Y_i=8$ and $r_i=3$, then the eight community incidences of $i$ can be allocated, for instance, as
\(
a_{i1}=3, a_{i2}=3, a_{i3}=2. 
\)
Each incidence is therefore assigned to exactly one membership. No incidence is duplicated, and the total remains
\(
a_{i1}+a_{i2}+a_{i3}=8=Y_i.
\)

Each unit of $a_{ij}$ becomes a labeled incidence ticket $(i,j)$. The second component is not another membership declaration. It records that this particular incidence of $i$ is budgeted under community $C_j$. Let
\begin{equation}
P_j=\sum_{i\notin\Ocal} a_{ij} 
\label{eq:community_volume}
\end{equation}
be the incidence volume of the ticket pool owned by $C_j$. Then
\begin{equation}
\sum_{j=1}^{\ell}P_j
=
\sum_{i\notin\Ocal}Y_i,
\label{eq:ticket_conservation}
\end{equation}
so the split does not change the total target degree.

\subsection{Hyperedge sizes, composition, and ownership}

The size scheduler of \habcd{} is applied to each labeled pool. Its formula is easier to read by separating the residual volume from the renormalized target share. When sizes larger than $d$ have already been scheduled, define
\begin{equation}
R_{j,d}
=
P_j-\sum_{f=d+1}^{L} f\,m_{j,f},
\qquad
Q_d=\sum_{f=2}^{d}q_f.
\label{eq:residual}
\end{equation}
Here $R_{j,d}$ is the number of tickets still available, while $q_d/Q_d$ is the fraction of the remaining target volume assigned to size $d$. Since a size $d$ hyperedge consumes $d$ tickets, the scheduler becomes
\begin{equation}
m_{j,d}
=
\left\lfloor
\frac{q_d}{Q_d}
\frac{R_{j,d}}{d}
\right\rfloor,
\qquad
d=L,L-1,\ldots,2.
\label{eq:scheduler}
\end{equation}
This is the same descending size principle as in \habcd{}, now applied to a community pool whose incidences carry owner labels. Any final remainder is transferred to the background pool rather than discarded.

The $w_{c,d}$ mechanism is also inherited. A type $(c,d)$ skeleton has $d$ slots, of which $c>d/2$ are dominant slots for the owner community. Tickets are divided between dominant and filler pools using the same proportional allocation principle as in \habcd{}. The labels make the meaning of a dominant slot precise when a vertex has several memberships.

If a generated hyperedge contains labeled incidences
\(
[(v_1,j_1),\ldots,(v_d,j_d)],
\)
for community $j$, we define
\begin{equation}
\lambda_j(e)=|\{t:j_t=j\}|.
\label{eq:lambda}
\end{equation}
A community hyperedge owned by $C_j$ satisfies
\begin{equation}
\lambda_j(e)>\frac{|e|}{2}.
\label{eq:owner}
\end{equation}
Because two different labels cannot both occupy a strict majority of the same $d$ incidence positions, the generative owner is unique.

After generation, the observed hyperedge is only 
\(
e=\{v_1,\ldots,v_d\}.
\)
The labels remain benchmark metadata. This distinction matters because
$
\mu_j(e)=|e\cap C_j|
$
may exceed $|e|/2$ for several communities at the same time, whereas at most one label count $\lambda_j(e)$ can exceed $|e|/2$.

\subsection{Background component, simplicity, and limiting cases}

Background tickets contain only node identities. Their initial volume is $\sum_i Z_i$, augmented by the small remainders transferred from community pools. The same size scheduler is used, but background hyperedges have no owner.

The configuration construction can produce repeated vertices inside a hyperedge or duplicate hyperedges. In simple mode, the cleanup follows the rewiring principle of \habcd{}. Candidate swaps preserve node degrees and hyperedge sizes, and are accepted only when they reduce the number of invalid hyperedges without violating Eq.~\eqref{eq:owner}. Feasibility depends on the complete allocation $(a_{ij})$, not only on the final community sizes, because a node with many memberships divides its community budget among several pools.

The parent models appear as limiting cases of the construction. When $s_0=0$ and $\eta=1$, each vertex has one planted membership, so the label of every community ticket is immediate and the incidence bookkeeping reduces to the partition case of \habcd{}. When all hyperedges have size two, the construction becomes graph-valued and recovers the degree split and overlapping membership logic of \abcdoo{}.

\section{Results}

\paragraph{Experimental setup.}
All experiments were executed on the same machine equipped with an Intel Core i9-12900H CPU running at 2.50\,GHz and 32\,GB of RAM. The reference implementation is written in Python~3.12.3. Unless otherwise stated, we use $\eta=1.3$, $d_{\rm ref}=8$, $\rho=0.25$, $\xi=0.25$, an outlier fraction of $0.05$, the majority composition regime, and
$(q_2,q_3,q_4,q_5,q_6)=(0.10,0.20,0.30,0.25,0.15)$.
Parameters that are varied in a given experiment are specified explicitly.

\subsection{Does overlap preserve the \habcd{}  backbone?}

The first question is whether introducing overlapping communities and outliers alters the higher-order controls inherited from \habcd{}. The experiments indicate that it does not. The degree sampler is unchanged, and the empirical degree distributions follow the requested truncated power-law at both $n=1{,}000$ and $n=10{,}000$. The primary community size distribution also retains the heavy-tailed behavior inherited from the parent models. Since these mechanisms are inherited, we summarize their validation rather than repeating the corresponding plots. The same conclusion holds for the hyperedge scheduler. With the non-uniform target
\[
(q_2,q_3,q_4,q_5,q_6)
=
(0.10,0.20,0.30,0.25,0.15),
\]
the largest absolute deviation between a mean realized incidence-volume share and its target is below $0.007$ over the tested values of $n$, $\xi$, and $d$. The majority and strict composition regimes also place their mass on the expected owner-label counts. Hence, overlap and outliers preserve the inherited $q_d$ and $w_{c,d}$ controls.

As a global diagnostic, the overlap-aware modularity $Q_{\rm ov}^{(2)}$~\cite{waffo2026hyfalo} decreases as expected as the background noise $\xi$ increases. Across the majority, linear, and strict composition regimes, $Q_{\rm ov}^{(2)}$ decreases as $\xi$ increases. At $\xi=0.05$, the strict regime gives approximately $0.541$, while the linear and majority regimes are close to $0.464$. At $\xi=0.50$, the three values lie between approximately $0.22$ and $0.28$.

\subsection{Does the hypergraph construction preserve the overlap controls?}

\begin{figure}[t]
\centering
\includegraphics[width=0.92\linewidth]{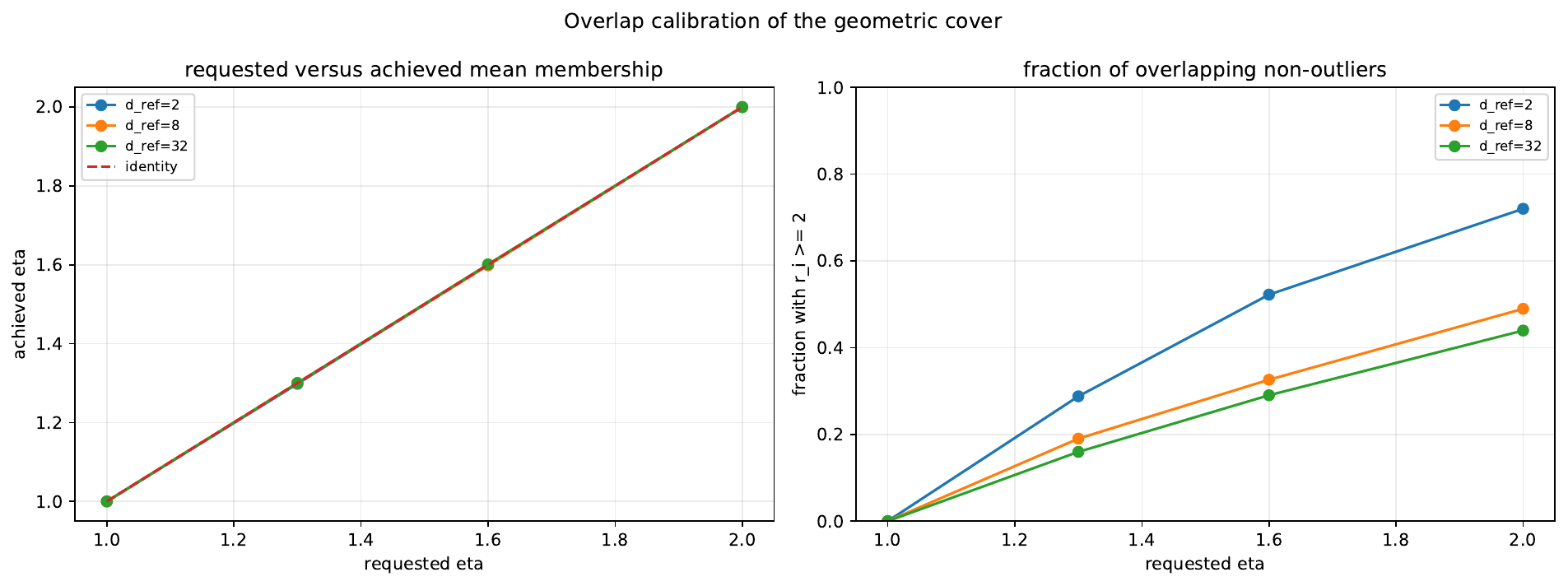}
\caption{Overlap calibration. Left: requested and achieved mean membership. Right: fraction of non-outliers with at least two memberships for three latent dimensions.}
\label{fig:overlap}
\end{figure}

The second question is whether embedding the \abcdoo{} cover into the higher-order construction preserves the intended overlap controls. Figure~\ref{fig:overlap} shows that the achieved value of $\widehat{\eta}$ follows the requested mean membership closely. The latent dimension does not change this total membership volume, but it changes how that volume is distributed among vertices. At $\eta=1.3$, approximately $29\%$ of non-outliers overlap for $d_{\rm ref}=2$, compared with about $19\%$ for $d_{\rm ref}=8$ and $16\%$ for $d_{\rm ref}=32$. Thus $\eta$ controls the amount of membership volume, while $d_{\rm ref}$ controls its geometry.

\begin{figure}[t]
\centering
\includegraphics[width=0.95\linewidth]{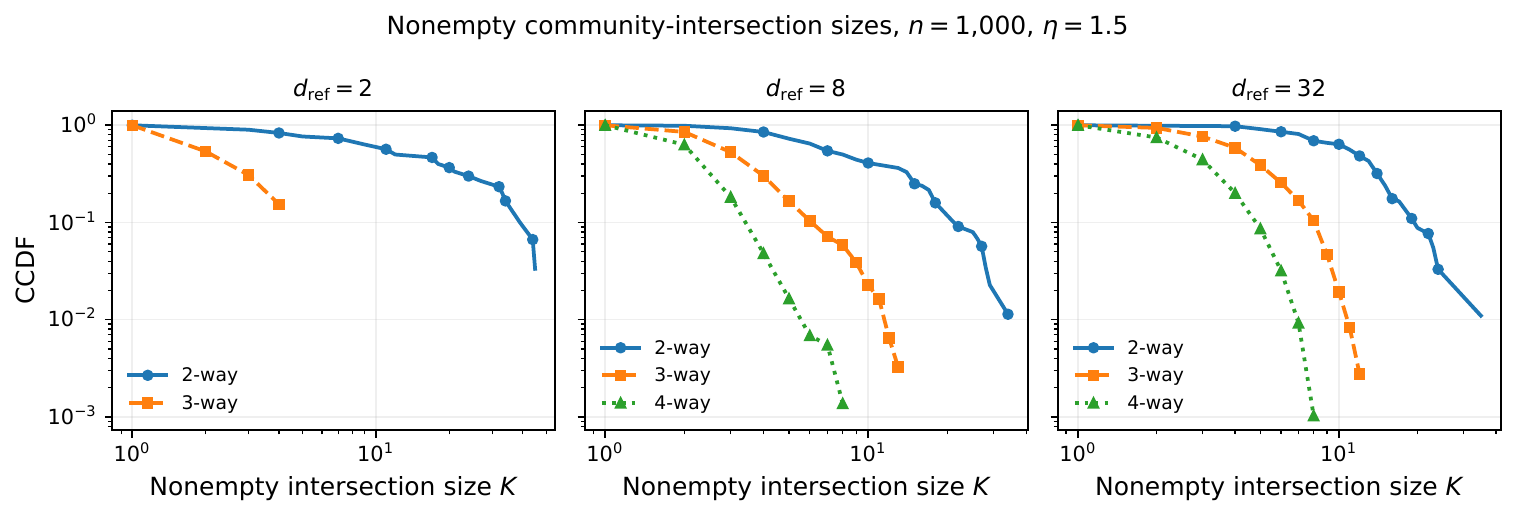}
\caption{CCDFs of nonempty community intersection sizes for $n=1{,}000$ and $\eta=1.5$.}
\label{fig:intersections}
\end{figure}

The same geometric effect appears in membership multiplicities and higher-order intersections. At $n=1{,}000$ and $\eta=1.5$, the maximum multiplicities observed in the corresponding samples are $3$, $9$, and $12$ for latent dimensions $2$, $8$, and $32$, respectively. Figure~\ref{fig:intersections} further shows that, in dimension $2$, overlap is concentrated in fewer and larger pairwise regions, whereas in dimensions $8$ and $32$ the same membership volume is distributed over many more combinations of communities. In the displayed samples, dimension $2$ gives $38$ nonempty pairwise intersections and no four-way intersection, while dimension $32$ gives $135$ pairwise, $531$ three-way, and $1{,}135$ four-way intersections.

%\rev{Les labels ne sont pas lisibles sur cette figure et c'est limite sur les autres...}

\begin{figure}[t]
\centering
\includegraphics[width=0.6\linewidth]{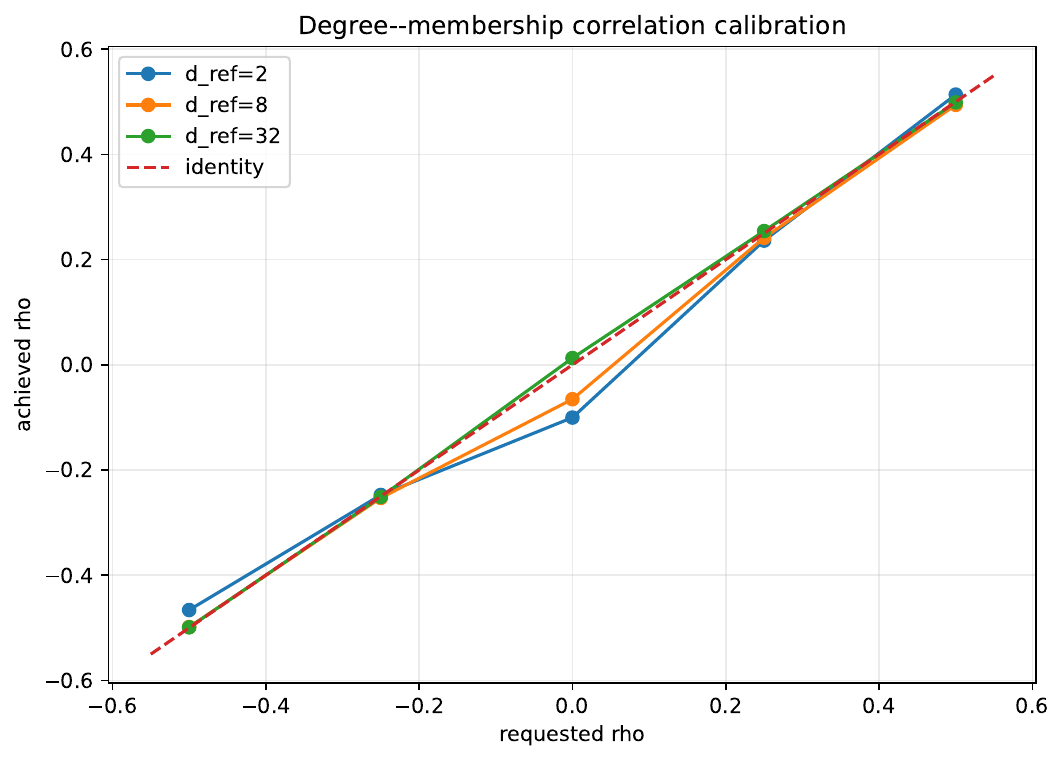}
\caption{Requested and achieved correlation between target degree and membership multiplicity.}
\label{fig:rho}
\end{figure}

The degree--membership correlation is also preserved as a controllable quantity. Figure~\ref{fig:rho} compares requested and achieved Pearson correlations. For $d_{\rm ref}=32$, requested values $(-0.5,-0.25,0,0.25,0.5)$ produce approximately $(-0.499,-0.251,0.013,0.254,0.499)$. Lower latent dimensions can impose stronger finite-sample restrictions because they generate less diverse membership counts. Together, these results show that the higher-order construction does not destroy the main overlap controls inherited from \abcdoo{}.

\subsection{Are labeled incidences necessary and structurally valid?}

% The third question concerns the mechanism introduced specifically to combine overlap with the community-hyperedge construction of \habcd{}. Crucially, the ownership ambiguity motivating labeled incidences is not merely a theoretical possibility. In the representative simple instance \rev{Ca ne couterait pas cher de présenteer une sule instance dans le tableau mais d'en calculer plusieurs pour donner une valeur moyenne pour le 3,34\% du genre "sur 100 instances générées, on observe..." peut-être même en faisant varier quelques paramètres pour dire que "la proportion est stable/augmente/diminue avec $\eta$ ou avec le degré.}of Table~\ref{tab:simple}, $96.66\%$ of community-generated hyperedges have an observed strict majority in exactly one planted community, but $3.34\%$ have a strict majority in two planted communities simultaneously. For these hyperedges, vertex memberships alone therefore do not identify a unique dominant community.

% Labeled incidences remove this ambiguity at generation time. Hence the same experiment simultaneously establishes the necessity and the validity of the mechanism: observed memberships are ambiguous for $3.34\%$ of community-generated hyperedges, whereas the number of hyperedges with multiple label-defined generative owners is zero. The ambiguity therefore occurs in the generated overlapping cover, but it does not propagate to the generative ownership mechanism.

The third question concerns the mechanism introduced specifically to combine overlap with the community-hyperedge construction of \habcd{}. Crucially, the ownership ambiguity motivating labeled incidences is not merely a theoretical possibility. To assess whether this ambiguity is systematic rather than realization-specific, we generated $100$ independent instances with $n=10{,}000$ for each of $\eta\in\{1.1,1.3,1.5\}$. The fraction of community-generated hyperedges having strict observed majorities in at least two planted communities was $0.45\%\pm0.08\%$, $1.85\%\pm0.18\%$, and $3.73\%\pm0.28\%$, respectively. Thus, observed-majority ambiguity increases with the amount of overlap. 
In contrast, across all $300$ realizations, no hyperedge had multiple label-defined generative owners, as guaranteed by Eq.~\eqref{eq:owner}. This provides an additional validation of the implementation.
% Labeled incidences therefore resolve the ownership ambiguity at generation time even when the observed overlapping cover admits several strict community majorities.

The same construction preserves the intended treatment of outliers. When the outlier fraction is increased from $0$ to $0.20$, the background incidence share rises from approximately $0.305$ to $0.449$, and the fraction of hyperedges containing at least one outlier reaches about $0.353$. At the same time, the number of community-generated hyperedges containing an outlier remains zero throughout the sweep, as required by Eq.~\eqref{eq:outlier_split}.

% Finally, Table~\ref{tab:simple} summarizes the structural invariants on a representative simple instance. All target degrees are realized exactly. There are no duplicated hyperedges, no repeated vertices inside a hyperedge, no owner-majority violations, and no planted memberships for outliers. The achieved mean membership is exactly $1.3$.

% \rev{Maintenant que tu as un code efficace ça serait probablement mieux de donner ça pour $n=10000$. Le fait que ce soit une seule instance peut aussi poser question. Est-ce que tu as choisi la première qui venait ou une qui marche bien. La question est plus générale dans l'article, on ne sait jamais vraiment ce qui est sur une instance, quelles sont les marques d'erreur, etc.}
% \begin{table}[t]
% \centering
% \caption{Representative simple \habcdoo{} instance.}
% \label{tab:simple}
% \small
% \begin{tabular}{lr@{\qquad}lr}
% \toprule
% Quantity & Value & Quantity & Value \\
% \midrule
% Nodes $n$ & 600 & Hyperedges $m$ & 814 \\
% Communities $\ell$ & 6 & Outliers $s_0$ & 30 \\
% Achieved $\widehat{\eta}$ & 1.300 & Overlapping fraction & 0.195 \\
% Mean target degree & 4.195 & Maximum target degree & 8 \\
% Degree mismatches & 0 & Duplicate hyperedges & 0 \\
% Repeated vertex hyperedges & 0 & Owner violations & 0 \\
% $Q_{\rm ov}^{(2)}$ & 0.332 & Outlier membership errors & 0 \\
% \bottomrule
% \end{tabular}
% \end{table}

Finally, Table~\ref{tab:simple} validates the structural invariants on a simple instance with $n=10{,}000$. To avoid post-hoc selection, the retry sequence starts from the pre-specified seed $42$ and retains the first valid realization. Seed $42$ was valid on the first attempt. All target degrees are realized exactly, with no duplicate hyperedges, repeated vertices within hyperedges, owner-majority violations, or outlier-membership errors.

\begin{table}[t]
\centering
\caption{Validation of a simple \habcdoo{} instance with $n=10{,}000$, using the default parameters $\eta=1.3$, $\rho=0.25$, $\xi=0.25$, $d_{\rm ref}=8$, and an outlier fraction of $0.05$.}
\label{tab:simple}
\small
\begin{tabular}{lr@{\qquad}lr}
\toprule
Quantity & Value & Quantity & Value \\
\midrule
Nodes $n$ & 10,000 & Hyperedges $m$ & 23,065 \\
Communities $\ell$ & 79 & Outliers $s_0$ & 500 \\
Achieved $\widehat{\eta}$ & 1.301 & Overlapping fraction & 0.195 \\
Achieved $\rho$ & 0.251 & Accepted seed & 42 \\
Attempts & 1 & Degree mismatches & 0 \\
Duplicate hyperedges & 0 & Repeated vertex hyperedges & 0 \\
Owner violations & 0 & Outlier membership errors & 0 \\
\bottomrule
\end{tabular}
\end{table}

\subsection{Does the reference implementation scale to larger instances?}
\label{subsec:scalability}

The final question concerns the practical scalability of the reference implementation. We consider
$
n\in\{1{,}000,5{,}000,10{,}000,25{,}000,50{,}000,100{,}000\},
$
with three independent seeds for each size. The maximum degree is set to
$
D=\lceil n^{0.45}\rceil,
$
while the maximum primary-community size is
$
\hat S=\min\{500,\lceil n^{0.70}\rceil\}.
$
The optional simple-hypergraph repair is disabled in this experiment.

\begin{figure}[t]
\centering
\includegraphics[width=0.65\linewidth]{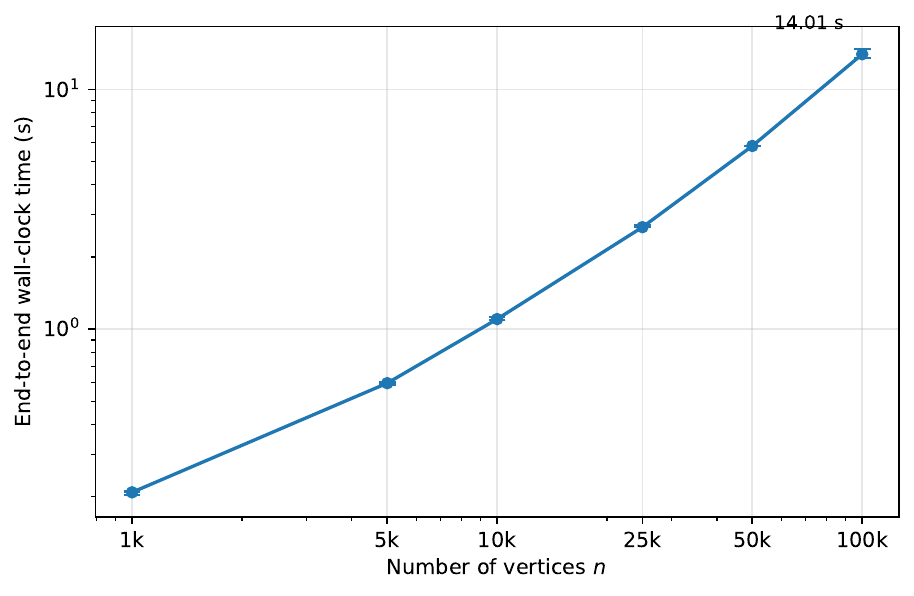}
\caption{End-to-end wall-clock time of the reference Python implementation as a function of the number of vertices. Points show the median over three independent seeds and error bars show the observed range. The optional simple-hypergraph repair is disabled.}
\label{fig:scalability}
\end{figure}

Figure~\ref{fig:scalability} reports end-to-end wall-clock times, including output serialization. Each point is the median over three independent seeds, and the error bars show the observed range. All $18$ generated instances satisfy the validation checks.

The median running times are $0.21$, $0.60$, $1.10$, $2.66$, $5.81$, and $14.01$ seconds, respectively. At $n=100{,}000$, the observed running times range from $13.53$ to $14.75$ seconds, and the median instance contains $244{,}582$ hyperedges. These results show that the optimized reference implementation generates validated instances with $10^5$ vertices within practical running times.

\section{Discussion and Limitations}

A central modeling choice in \habcdoo{} is to distinguish generative ownership from the community interpretation of an observed hyperedge. Under overlap, the same hyperedge may have a strict vertex majority in several planted communities, whereas its labeled incidences define a unique generative owner. The experiments confirm that this ambiguity is not realization-specific: its mean frequency increases from $0.45\%$ at $\eta=1.1$ to $3.73\%$ at $\eta=1.5$, while no hyperedge has multiple label-defined generative owners across the $300$ realizations. This distinction is therefore an intrinsic consequence of overlapping structure rather than an artifact of a particular instance.

The balanced allocation $(a_{ij})$ also introduces a modeling assumption: the memberships of a vertex are treated as symmetrically as possible, without explicit membership strengths. This parsimonious choice avoids additional parameters, but may be restrictive when memberships have very different structural importance. Weighted or otherwise non-uniform allocation rules would be a natural extension.

Feasibility can also be characterized more precisely. The present implementation uses conservative checks but deriving necessary and sufficient conditions for the allocation $(a_{ij})$ would better delimit the admissible parameter space.

Finally, the present work focuses on constructing and validating the benchmark rather than comparing community detection methods. A systematic evaluation would require several detector families, overlap-aware criteria, and controlled sweeps of $\xi$, $\eta$, $s_0$, $d_{\rm ref}$, $\rho$, and $w_{c,d}$. \habcdoo{} is intended to provide the controlled setting for such comparisons.

\section{Conclusion}

We introduced \habcdoo{}, which combines the native hypergraph construction of \habcd{} with the overlapping cover and outlier mechanism of \abcdoo{}. The central adaptation is a labeled incidence ticket $(i,j)$. It assigns each unit of community incidence to one planted membership, preserves the target degree, and gives a unique generative owner to community hyperedges even when the observed cover makes vertex majority ambiguous.

The experiments show that the inherited hypergraph controls remain stable after overlap is introduced. The resulting model retains explicit controls over mean membership, overlap geometry, and the association between degree and membership multiplicity. Outliers remain excluded from community generation, and a repaired simple instance satisfies the required degree, simplicity, and ownership constraints. Observed-majority ambiguity also occurs systematically in generated overlapping communities and increases with the amount of overlap, while label-defined generative ownership remains unique. This confirms that the ownership issue addressed by labeled incidences arises in practice rather than only as a theoretical possibility.

\paragraph{Reproducibility and code availability.}
The reference Python implementation, the toy example, and the experiment scripts are available at
\url{https://gitlab.univ-lr.fr/mwaffo01/habcd-o2}.
The repository records the parameters and random seeds used for reproducibility.

\paragraph{Acknowledgments.}
This research is partially supported by the French National Research Agency through the project ``INFLUENCEs - ANR-25-CE26-2995: Influencers Nurturing For Legitimate Understanding of Ethics, Networks and Consumer Empowerment''.

\bibliographystyle{spmpsci}
\bibliography{references}

@article{lfr2008,
  author  = {Lancichinetti, Andrea and Fortunato, Santo and Radicchi, Filippo},
  title   = {Benchmark Graphs for Testing Community Detection Algorithms},
  journal = {Physical Review E},
  volume  = {78},
  pages   = {046110},
  year    = {2008},
  doi     = {10.1103/PhysRevE.78.046110}
}

@article{lfr2009,
  author  = {Lancichinetti, Andrea and Fortunato, Santo},
  title   = {Benchmarks for Testing Community Detection Algorithms on Directed and Weighted Graphs with Overlapping Communities},
  journal = {Physical Review E},
  volume  = {80},
  pages   = {016118},
  year    = {2009},
  doi     = {10.1103/PhysRevE.80.016118}
}

@article{abcd2021,
  author  = {Kami{\'n}ski, Bogumi{\l} and Pra{\l}at, Pawe{\l} and Th{\'e}berge, Fran{\c{c}}ois},
  title   = {Artificial Benchmark for Community Detection ({ABCD}): Fast Random Graph Model with Community Structure},
  journal = {Network Science},
  volume  = {9},
  number  = {2},
  pages   = {153--178},
  year    = {2021}
}

@article{abcde2022,
  author  = {Kami{\'n}ski, Bogumi{\l} and Olczak, Tomasz and Pankratz, Bartosz and Pra{\l}at, Pawe{\l} and Th{\'e}berge, Fran{\c{c}}ois},
  title   = {Properties and Performance of the {ABCDe} Random Graph Model with Community Structure},
  journal = {Big Data Research},
  volume  = {30},
  pages   = {100348},
  year    = {2022}
}

@article{abcdoutlier2023,
  author  = {Kami{\'n}ski, Bogumi{\l} and Pra{\l}at, Pawe{\l} and Th{\'e}berge, Fran{\c{c}}ois},
  title   = {Artificial Benchmark for Community Detection with Outliers ({ABCD}+o)},
  journal = {Applied Network Science},
  volume  = {8},
  pages   = {25},
  year    = {2023}
}

@article{habcd2023,
  author  = {Kami{\'n}ski, Bogumi{\l} and Pra{\l}at, Pawe{\l} and Th{\'e}berge, Fran{\c{c}}ois},
  title   = {Hypergraph Artificial Benchmark for Community Detection (h--{ABCD})},
  journal = {Journal of Complex Networks},
  volume  = {11},
  number  = {4},
  pages   = {cnad028},
  year    = {2023},
  doi     = {10.1093/comnet/cnad028}
}

@article{abcdoo2025,
  author = {Barrett, Jordan and DeWolfe, Ryan and Kamiński, Bogumił and Pralat, Pawel and Smith, Aaron and Theberge, François},
  title = {The artificial benchmark for community detection with outliers and overlapping communities ({ABCD}+$o^2$)},
  journal = {Journal of Complex Networks},
  volume = {14},
  number = {4},
  year = {2026},
  doi = {10.1093/comnet/cnag023}
}

@article{battiston2020,
  author  = {Battiston, Federico and Cencetti, Giulia and Iacopini, Iacopo and Latora, Vito and Lucas, Maxime and Patania, Alice and Young, Jean-Gabriel and Petri, Giovanni},
  title   = {Networks Beyond Pairwise Interactions: Structure and Dynamics},
  journal = {Physics Reports},
  volume  = {874},
  pages   = {1--92},
  year    = {2020}
}

@article{benson2016,
  author  = {Benson, Austin R. and Gleich, David F. and Leskovec, Jure},
  title   = {Higher-Order Organization of Complex Networks},
  journal = {Science},
  volume  = {353},
  number  = {6295},
  pages   = {163--166},
  year    = {2016}
}

@article{palla2005,
  author  = {Palla, Gergely and Der{\'e}nyi, Imre and Farkas, Ill{\'e}s and Vicsek, Tam{\'a}s},
  title   = {Uncovering the Overlapping Community Structure of Complex Networks in Nature and Society},
  journal = {Nature},
  volume  = {435},
  pages   = {814--818},
  year    = {2005},
  doi     = {10.1038/nature03607}
}

@article{yang2014,
  author  = {Yang, Jaewon and Leskovec, Jure},
  title   = {Overlapping Communities Explain Core--Periphery Organization of Networks},
  journal = {Proceedings of the IEEE},
  volume  = {102},
  number  = {12},
  pages   = {1892--1902},
  year    = {2014}
}

@inproceedings{waffo2026hyfalo,
  author    = {Waffo Kemgne, Martin and Guillaume, Jean-Loup and Demko, Christophe and Temfack, Dhorasso and Bertet, Karell},
  title     = {{HyFALO}: Detecting Communities in Hypergraphs with Formal Concept Analysis},
  booktitle = {The 18th International Conference on Advances in Social Networks Analysis and Mining (ASONAM 2026)},
  year      = {2026},
  note      = {Accepted paper; Rabat, Morocco; HAL: hal-05684650}
}

\end{document}